%% file: main2.tex
\documentclass[preprint,12pt]{elsarticle}

\usepackage{amsmath,amssymb}
\usepackage{graphicx}
\usepackage{booktabs}
\usepackage{siunitx}
\usepackage{xspace}
\usepackage[hidelinks]{hyperref}
\usepackage{lineno}

\graphicspath{{figs/}}
\input{validation_macros}
\input{macros}
\providecommand{\AucKnnMax}{\textbf{??}}
\providecommand{\AucSpreadMax}{\textbf{??}}
\providecommand{\BestCls}{\textbf{??}}
\providecommand{\BestDet}{\textbf{??}}
\providecommand{\BestDetMeanAuc}{\textbf{??}}

\providecommand{\BestReg}{\textbf{??}}
\providecommand{\BiasOb}{\textbf{??}}
\providecommand{\BiasPr}{\textbf{??}}
\providecommand{\ClsIdAcc}{\textbf{??}}
\providecommand{\ClsMinAcc}{\textbf{??}}
\providecommand{\ConfHalf}{\textbf{??}}
\providecommand{\CovId}{\textbf{??}}
\providecommand{\CovMin}{\textbf{??}}
\providecommand{\DdeltLtwo}{\textbf{??}}
\providecommand{\DdeltN}{\textbf{??}}
\providecommand{\DsOb}{\textbf{??}}
\providecommand{\DsPr}{\textbf{??}}
\providecommand{\FigOneD}{\textbf{??}}
\providecommand{\IdMedErr}{\textbf{??}}
\providecommand{\IdMedErrMax}{\textbf{??}}
\providecommand{\IdMedErrMin}{\textbf{??}}
\providecommand{\MitBase}{\textbf{??}}
\providecommand{\MitBaseDtwo}{\textbf{??}}
\providecommand{\MitBaseDzero}{\textbf{??}}
\providecommand{\MitBaseIdErr}{\textbf{??}}
\providecommand{\MitMixed}{\textbf{??}}
\providecommand{\MitMixedDtwo}{\textbf{??}}
\providecommand{\MitMixedDzero}{\textbf{??}}
\providecommand{\MitMixedIdErr}{\textbf{??}}
\providecommand{\MitPhys}{\textbf{??}}
\providecommand{\MitPoly}{\textbf{??}}
\providecommand{\MitRobust}{\textbf{??}}
\providecommand{\MrelMax}{\textbf{??}}
\providecommand{\MrelMin}{\textbf{??}}
\providecommand{\NoisePct}{\textbf{??}}
\providecommand{\ObMedErr}{\textbf{??}}
\providecommand{\PolMeanAuc}{\textbf{??}}
\providecommand{\PrMedErr}{\textbf{??}}
\providecommand{\RobustFracPhys}{\textbf{??}}
\providecommand{\RobustNfeat}{\textbf{??}}
\providecommand{\SelAll}{\textbf{??}}
\providecommand{\SelEighty}{\textbf{??}}
\providecommand{\SphLtwo}{\textbf{??}}
\providecommand{\SphMax}{\textbf{??}}
\providecommand{\SphN}{\textbf{??}}
\providecommand{\WorstMedErr}{\textbf{??}}
\providecommand{\AucEpsMax}{\textbf{??}}
\providecommand{\MahaBelowEps}{\textbf{??}}
\providecommand{\CovSphLib}{\textbf{??}}
\providecommand{\MitPolyIdErr}{\textbf{??}}
\providecommand{\MitRobustDzero}{\textbf{??}}
\providecommand{\MitPhysDzero}{\textbf{??}}
\providecommand{\XmaxDone}{\textbf{??}}
\providecommand{\XmaxDtwo}{\textbf{??}}
\providecommand{\XmaxDzero}{\textbf{??}}
\providecommand{\ProdVerN}{\textbf{??}}
\providecommand{\ProdVerMax}{\textbf{??}}
\providecommand{\ProdVerMed}{\textbf{??}}
\providecommand{\ProdVerPct}{\textbf{??}}

\journal{Journal of Quantitative Spectroscopy and Radiative Transfer}

\begin{document}

\begin{frontmatter}

\title{Detecting and Mitigating Shape-Induced Bias in Scattering-Based Microplastic Characterization}

\author{Sinan Genc\corref{cor1}}
\ead{sinan.genc@agu.edu.tr}
\cortext[cor1]{Corresponding author.}
\address{Department of Electrical and Electronics Engineering, Abdullah G\"ul University, Kayseri, Turkey}

\begin{abstract}
Machine-learning models that infer the size and polymer type of microplastics from angular light scattering are almost always trained on Lorenz--Mie spectra of spheres, whereas real microplastic particles are fragments, films, and fibers. We quantify how this sphere assumption propagates into the estimates and show how the resulting bias can be detected and reduced. A multi-wavelength (405, 450, 520, and 650~nm) T-matrix library of randomly oriented spheroids in water was computed for polystyrene, poly(methyl methacrylate), polyethylene terephthalate, and polycarbonate with measured dispersion, within a mapped and cross-validated convergence region of the solver, which reproduces the Lorenz--Mie limit to within $\SphLtwo$ (relative $L_2$ deviation). A sphere-trained regressor with a median size error of \IdMedErr\% on held-out spheres deviates by \PrMedErr\% and \ObMedErr\% for prolate and oblate spheroids with aspect ratios of 1/2 and 2 (up to \WorstMedErr\% across seven model families), and polymer identification falls to \ClsMinAcc\%. The errors are systematic and are mapped in a validity diagram over size and aspect ratio. Conformal prediction intervals calibrated on spheres lose their coverage under this shape shift, falling to \CovMin\% for 90\% intervals. The \BestDet\ score flags non-spherical inputs without shape labels (mean AUROC \BestDetMeanAuc), whereas a global Mahalanobis distance fails for mildly non-spherical particles; the polarimetric ratio $Z_{22}/Z_{11}$, identically unity for spheres, offers a physics-based indicator. Training on a few spheroidal shapes reduces the median size error for unseen aspect ratios from \MitBase\% to \MitMixed\% within the size range of the training shapes, while preserving accuracy on spheres. The library, analysis code, and figure scripts are released openly.
\end{abstract}


\end{frontmatter}

\section{Introduction}
\label{sec:intro}

Microplastics are a chemically and morphologically diverse class of contaminants. Their size, shape, and polymer composition govern transport, bioavailability, and toxicity, and environmental samples contain a continuum of fragments, films, foams, and fibers rather than spheres~\cite{Rochman2019,KooiKoelmans2019,Kooi2021}. Harmonized definitions therefore treat shape as a primary descriptor alongside size and composition~\cite{Hartmann2019}. Optical methods that infer these properties directly from scattered light are attractive for rapid and low-cost monitoring of water samples, and the inherent optical properties of microplastic suspensions, including their polarized angular scattering, have recently been measured~\cite{Koestner2024}.

In earlier work we showed that the angular distribution of light scattered by micrometer-sized polymer particles in water carries distinct signatures of particle size and refractive index~\cite{Genc2023RSOS}, that the refractive index of the host medium affects such scattering-based characterization~\cite{Genc2024PLP}, and that machine-learning models trained on Lorenz--Mie simulations can estimate size, material type, and concentration of micro-particles in liquid samples~\cite{Genc2024SNA}; an overview of optical scattering and machine learning for microplastic detection is given in Ref.~\cite{Genc2026CRC}. This sphere-based training strategy is common because Lorenz--Mie theory is exact, fast, and available in mature codes~\cite{BohrenHuffman1983,miepython,Wriedt2009}. It also encodes an assumption that environmental particles do not satisfy. How strongly the assumption biases the estimates, where a sphere-trained model can still be trusted, and how the bias can be recognized in the absence of shape labels are open questions for scattering-based microplastic analysis.

The atmospheric optics community has studied the consequences of non-sphericity for decades. Phase functions of randomly oriented spheroids differ markedly from those of volume- or projected-area-equivalent spheres, and Mie-based retrievals of non-spherical dust can produce significant errors, which motivated spheroid shape mixtures as standard model particles~\cite{Mishchenko1997JGR,Dubovik2006,Nousiainen2009,Kahnert2014}. Rigorous solvers for non-spherical scatterers, in particular the T-matrix method based on the extended boundary condition~\cite{Waterman1971,Mishchenko1996Review,Mishchenko2009Tutorial,Kahnert2016}, make such libraries computable, and their random-orientation implementations provide orientation averages analytically~\cite{Mishchenko1998Capabilities}. Polarization offers an additional handle, because depolarization is a direct signature of non-sphericity~\cite{MishchenkoHovenier1995}.

Machine learning has been applied to non-spherical scattering in two directions. Forward emulators approximate the single-scattering properties of non-spherical particles over broad size-parameter ranges~\cite{Bi2024}. Inverse models estimate size or shape from scattering patterns: supervised learning has been used to size non-spherical particles~\cite{Moon2020}, to characterize hexagonal prisms from modeled two-dimensional patterns~\cite{Salawu2017}, and T-matrix-based retrievals have been developed for angular-resolved elastic scattering of non-spherical particles~\cite{Islam2020}. For laser diffraction, the systematic artefacts produced when needle-like particles are interpreted as spheres have been modeled explicitly~\cite{Agimelen2017}. What has not been established is a quantitative account of the bias that the sphere assumption introduces into machine-learning-based microplastic characterization, together with practical tools to detect it and to reduce it.

This work provides that account. Its contributions are as follows.
(i) A multi-wavelength scattering library of randomly oriented spheroids is computed for four common polymers in water with measured dispersion of polymers and water, inside an explicitly mapped and cross-validated convergence region of the T-matrix solver.
(ii) The bias of sphere-trained regressors and classifiers is quantified across seven model families and summarized in a validity map over size and aspect ratio, and its systematic part is related to equivalent-sphere definitions.
(iii) Label-free detection of shape-induced out-of-distribution inputs is evaluated, including a polarimetric indicator that is exactly unity for spheres, and the reliability of conformal prediction intervals under shape shift is tested.
(iv) Mitigation strategies are compared, showing that a small number of spheroidal training shapes generalizes to unseen aspect ratios without degrading accuracy on spheres.
The complete simulation and analysis pipeline is released~\cite{Genc2026Zenodo} so that the library can be regenerated, extended, and used as a benchmark.

\section{Methods}
\label{sec:methods}

\subsection{Scattering geometry and observables}
\label{sec:geometry}

Plane-wave illumination of particles suspended in water is considered at four vacuum wavelengths, $\lambda_0 = 405$, 450, 520, and 650~nm, which correspond to common laser-diode lines; three of them are the nominal wavelengths of our angular scattering setup~\cite{Genc2023RSOS}. All quantities are evaluated in the host medium, with wavelength $\lambda = \lambda_0/n_\mathrm{med}$ and relative refractive index $m = (n_\mathrm{p} + i k_\mathrm{p})/n_\mathrm{med}$, where $n_\mathrm{p}$ and $k_\mathrm{p}$ are the real and imaginary parts of the polymer index. Particle size is described by the diameter of the volume-equivalent sphere, $d_v$, and the size parameter
\begin{equation}
  x = \frac{\pi d_v n_\mathrm{med}}{\lambda_0}.
  \label{eq:x}
\end{equation}

\begin{figure*}[t]
  \centering
  \includegraphics[width=\textwidth]{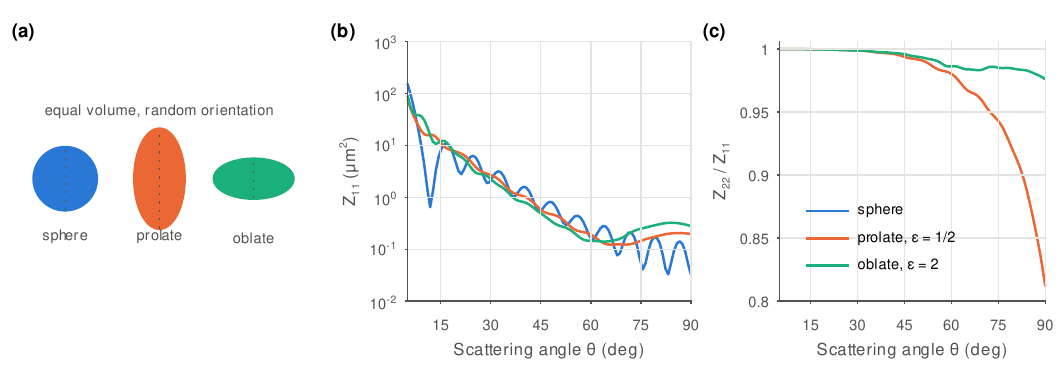}
  \caption{(a) Cross sections of equal-volume spheroids considered in this work. (b) Phase-matrix element $Z_{11}(\theta)$ of randomly oriented PS particles in water with $d_v = \FigOneD~\mu$m at $\lambda_0 = 520$~nm for a sphere and for prolate and oblate spheroids. (c) Polarimetric ratio $Z_{22}/Z_{11}$, which is identically unity for spheres.}
  \label{fig:shapes}
\end{figure*}

For unpolarized illumination the detected signal is proportional to the $(1,1)$ element of the phase matrix, $Z_{11}(\theta)$, which is evaluated at 101 equidistant scattering angles between $5^\circ$ and $90^\circ$, the angular window of our measurement and processing pipeline~\cite{Genc2023RSOS}. The elements $Z_{12}$ and $Z_{22}$ are stored as well. For homogeneous isotropic spheres $Z_{22} \equiv Z_{11}$~\cite{BohrenHuffman1983}, so that any departure of $Z_{22}/Z_{11}$ from unity is a polarimetric signature of non-sphericity (Fig.~\ref{fig:shapes}c).

\subsection{Optical constants}
\label{sec:optconst}

\begin{figure*}[t]
  \centering
  \includegraphics[width=\textwidth]{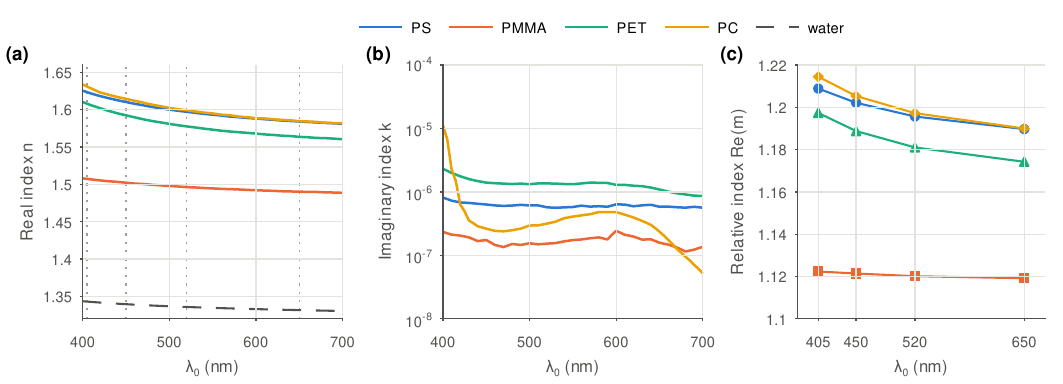}
  \caption{Optical constants. (a) Real refractive index of the polymers~\cite{Zhang2020AO} and of water~\cite{Daimon2007}; dotted lines mark the four wavelengths. (b) Imaginary index of the polymers. (c) Real part of the relative refractive index in water at the four wavelengths.}
  \label{fig:optical}
\end{figure*}

The refractive index of water at 20~$^\circ$C is taken from the Sellmeier formula of Daimon and Masumura~\cite{Daimon2007}. Polymer optical constants are taken from the ellipsometric measurements of Zhang et al.~\cite{Zhang2020AO}, which cover 0.4--2~$\mu$m and thus all four wavelengths with one consistent data set, for polystyrene (PS), poly(methyl methacrylate) (PMMA), polyethylene terephthalate (PET), and polycarbonate (PC). The tabulated values compiled in the refractiveindex.info database~\cite{Polyanskiy2024} are interpolated linearly, and the measured extinction coefficients are retained (Fig.~\ref{fig:optical}, Table~\ref{tab:ri}). For PMMA, the first of the two reported commercial samples is used; the second is lower in $n_\mathrm{p}$ by up to $8.1\times10^{-3}$ at our wavelengths. As an independent check, the dispersion formulas of Sultanova et al.~\cite{Sultanova2009} agree with the adopted values to within $3.2\times10^{-3}$ (PS) and $2.3\times10^{-3}$ (PMMA) at 450, 520, and 650~nm. The real part of the relative index spans $\MrelMin \le \mathrm{Re}\,m \le \MrelMax$, so that PS, PET, and PC form a closely spaced group and PMMA is well separated (Fig.~\ref{fig:optical}c). This configuration makes polymer identification sensitive to small, systematic changes of the angular pattern, which is precisely the regime in which shape effects are expected to matter.

\begin{table}[t]
  \centering
  \caption{Refractive indices at 20~$^\circ$C: water~\cite{Daimon2007} and polymers~\cite{Zhang2020AO} ($n_\mathrm{p}$), with the real part of the relative index in water in parentheses.}
  \label{tab:ri}
  \small
  \begin{tabular}{lcccc}
    \toprule
    $\lambda_0$ (nm) & 405 & 450 & 520 & 650 \\
    \midrule
    Water & 1.3431 & 1.3396 & 1.3359 & 1.3317 \\
    PS   & 1.6236 (1.209) & 1.6104 (1.202) & 1.5972 (1.196) & 1.5843 (1.190) \\
    PMMA & 1.5074 (1.122) & 1.5023 (1.121) & 1.4964 (1.120) & 1.4904 (1.119) \\
    PET  & 1.6081 (1.197) & 1.5925 (1.189) & 1.5777 (1.181) & 1.5637 (1.174) \\
    PC   & 1.6312 (1.214) & 1.6147 (1.205) & 1.5993 (1.197) & 1.5847 (1.190) \\
    \midrule
    $k_\mathrm{p}$ & \multicolumn{4}{c}{$1.5\times10^{-7}$ (PMMA) to $6.7\times10^{-6}$ (PC, 405~nm)} \\
    \bottomrule
  \end{tabular}
\end{table}

\subsection{Forward models}
\label{sec:forward}

\paragraph{Spheres}
Scattering by homogeneous spheres is computed with the Lorenz--Mie solution~\cite{BohrenHuffman1983} as implemented in \texttt{miepython} (v3.3.1)~\cite{miepython}. The amplitude functions are rescaled to the Bohren--Huffman convention, which was verified by requiring that the integral of $Z_{11}$ over the full solid angle reproduces the scattering cross section.

\paragraph{Randomly oriented spheroids}
Spheroids in random orientation are modeled with the T-matrix method based on the extended boundary condition method (EBCM)~\cite{Waterman1971,Mishchenko1996Review}, using the random-orientation codes of Mishchenko and Travis~\cite{Mishchenko1998Capabilities,MishchenkoTravisLacis2002}. The T-matrix is computed once in the particle frame, and the orientation-averaged scattering matrix is obtained analytically from its expansion in generalized spherical functions~\cite{Mishchenko1996Review}. Both the double-precision code (\texttt{tmd}) and the extended-precision (REAL*16) code (\texttt{tmq}) are used: a computation is attempted with \texttt{tmd} and repeated with \texttt{tmq} if it does not converge, and \texttt{tmq} is used directly in parameter regions where \texttt{tmd} is known to fail. The Fortran sources were taken from the copy distributed with the ARTS radiative transfer package~\cite{ARTS} and modified only to read their input from standard input, to treat monodisperse particles through a size interval of relative width $2\times10^{-7}$, and to write the expansion coefficients at full precision. The shape is specified by the aspect ratio $\varepsilon = a/b$ of the semi-axes perpendicular ($a$) and parallel ($b$) to the symmetry axis, so that $\varepsilon > 1$ denotes oblate and $\varepsilon < 1$ prolate spheroids (Fig.~\ref{fig:shapes}a). The convergence parameter is $\delta = 10^{-7}$ and the surface-integration parameter is $N_\mathrm{DGS} = 2$. Phase-matrix elements are reconstructed at the 101 angles as $Z_{ij}(\theta) = (C_\mathrm{sca}/4\pi) F_{ij}(\theta)$, where $F_{ij}$ is the normalized scattering matrix.

\subsection{Numerical validation and convergence}
\label{sec:convergence}

With their original test inputs, the modified \texttt{tmd} and \texttt{tmq} programs reproduce the reference outputs distributed with the codes digit by digit, and the reconstruction of the phase matrix from the expansion coefficients reproduces the matrix printed by the original code to within its printed precision.

\begin{figure*}[t]
  \centering
  \includegraphics[width=\textwidth]{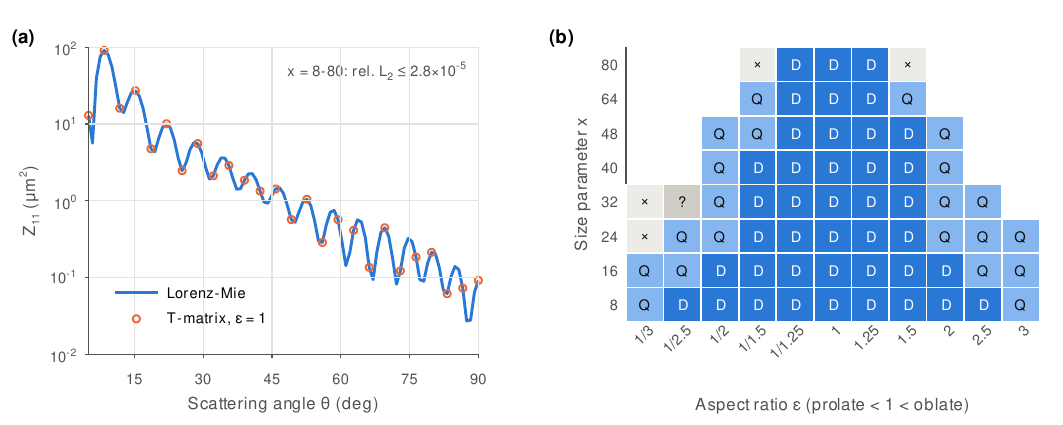}
  \caption{(a) $Z_{11}(\theta)$ of a sphere with $x = 32$ and $m = 1.21$ from the Lorenz--Mie solution (line) and from the random-orientation T-matrix code with $\varepsilon = 1$ (symbols). (b) Convergence map of the T-matrix code for spheroids with $m = 1.21$ and $\delta = 10^{-7}$. D: converged in double precision; Q: extended precision required; ?: converged but not confirmed with $\delta = 10^{-8}$; $\times$: not converged; blank: not computed.}
  \label{fig:validation}
\end{figure*}

In the sphere limit ($\varepsilon = 1$), the orientation-averaged T-matrix results were compared with the Lorenz--Mie solution for \SphN\ combinations of $x$ between 8 and 80 and $m = 1.11$ and 1.21. The relative $L_2$ deviation of $Z_{11}(\theta)$ over the angular window is at most $\SphLtwo$, and the largest local relative deviation, located at interference minima, is $\SphMax$ (Fig.~\ref{fig:validation}a).

The EBCM becomes numerically unstable for large size parameters combined with large departures from sphericity~\cite{Mishchenko1998Capabilities}. The accessible region was therefore mapped for $m = 1.21$, close to the upper end of our index range ($\mathrm{Re}\,m \le \MrelMax$), on a grid of eight size parameters between 8 and 80 and eleven aspect ratios between 1/3 and 3 (Fig.~\ref{fig:validation}b). A grid point was accepted only if the computation converged with $\delta = 10^{-7}$ and agreed with an independent computation with $\delta = 10^{-8}$; over \DdeltN\ such pairs, the largest relative $L_2$ difference is $\DdeltLtwo$. The accessible aspect-ratio range narrows with increasing size parameter, from $1/3 \le \varepsilon \le 3$ for $x \le 16$ to $1/2 \le \varepsilon \le 2$ for $x \le 48$ and $1/1.5 \le \varepsilon \le 1.5$ for $x \le 64$. All production computations were placed inside this region (Sect.~\ref{sec:params}). Because the largest relative index and the largest size parameter of D0 lie slightly beyond the mapped nodes, each production computation was in addition required to converge on its own, and a random \ProdVerPct\% of the T-matrix computations were recomputed with $\delta/10$ during production: over \ProdVerN\ such pairs, the largest relative $L_2$ difference of $Z_{11}$ is $\ProdVerMax$ (median $\ProdVerMed$).

\subsection{Scattering library}
\label{sec:params}

The aspect ratio is sampled as $\varepsilon = 2^{k/6}$ with integer $k$ ($k>0$ oblate, $k<0$ prolate, $k=0$ sphere), and $d_v$ in steps of 20~nm. Because each particle is described at all four wavelengths, the shortest wavelength, at which $x$ is largest, sets the size limits. Three domains follow from the convergence map (Table~\ref{tab:params}). Domain D1 provides the full shape range $1/2 \le \varepsilon \le 2$ for $1 \le d_v \le 4.6~\mu$m ($x \le \XmaxDone$ at 405~nm); domain D2 extends the size range to $6.14~\mu$m ($x \le \XmaxDtwo$) for mildly non-spherical particles; and domain D0 contains strongly non-spherical small particles ($\varepsilon$ up to $2^{9/6} \approx 2.83$, $x \le \XmaxDzero$) that are used for testing only. Every particle is computed for all four polymers and wavelengths. Spheres are computed with the Lorenz--Mie solution, and a dense sphere library ($d_v = 1$--$6.14~\mu$m in steps of 5~nm) is generated for training sphere-based models.

\begin{table}[t]
  \centering
  \caption{Parameter space of the scattering library. Size parameters $x$ are given at 405~nm, where they are largest.}
  \label{tab:params}
  \small
  \setlength{\tabcolsep}{3pt}
  \begin{tabular}{lll}
    \toprule
    Parameter & Value or range & Note \\
    \midrule
    Wavelengths $\lambda_0$ & 405, 450, 520, 650 nm & laser-diode lines \\
    Polymers & PS, PMMA, PET, PC & Table~\ref{tab:ri} \\
    Angles & $5^\circ$--$90^\circ$, 101 values & \\
    D1 & $d_v = 1.00$--$4.60~\mu$m, $k = -6,\dots,6$ & $\varepsilon = 1/2$--2, $x \le \XmaxDone$ \\
    D2 & $d_v = 4.62$--$6.14~\mu$m, $k = -3,\dots,3$ & $\varepsilon = 0.71$--1.41, $x \le \XmaxDtwo$ \\
    D0 (test only) & $d_v = 1.00$--$1.54~\mu$m, $k = \pm7, \pm8, \pm9$ & $\varepsilon$ up to 2.83, $x \le \XmaxDzero$ \\
    Spheres (training) & $d_v = 1.000$--$6.140~\mu$m, step 5 nm & Lorenz--Mie \\
    Orientation & random, analytical average & \\
    \bottomrule
  \end{tabular}
\end{table}

\subsection{Measurement model and features}
\label{sec:features}

To emulate an intensity-uncalibrated measurement, each angular profile is normalized to unit mean over the angular window at each wavelength, which removes the dependence on particle concentration and source power. Multiplicative Gaussian noise with a relative standard deviation of \NoisePct\%, representing a moderate level of detector and speckle noise after averaging, is applied independently at every angle and wavelength. Two feature sets are derived from the normalized profiles. The \emph{profile} features are the base-10 logarithms of the normalized intensity at 26 equally spaced angles per wavelength (104 features). The \emph{physical} descriptors are eight interpretable quantities per wavelength (32 features): the logarithmic slopes in the angular ranges $5^\circ$--$15^\circ$, $15^\circ$--$40^\circ$, and $40^\circ$--$90^\circ$; the forward-to-side intensity ratio; the contrast, dominant period, and number of maxima of the interference ripple after removal of a quadratic trend; and the angular centroid.

\subsection{Models and experiments}
\label{sec:ml}

Seven regression models are compared for the estimation of $\log d_v$: ridge regression, $k$-nearest neighbours (kNN), support-vector regression (SVR), random forest (RF)~\cite{Breiman2001}, extremely randomized trees (ET), histogram gradient boosting (HGB), and a multilayer perceptron (MLP), all implemented in scikit-learn~\cite{Pedregosa2011}. The corresponding classifiers are used for polymer identification. All models are trained on the dense sphere library with two independent noise realizations; every fifth sphere diameter is withheld as an in-distribution (ID) test set. Because the withheld diameters lie between training diameters, this test measures interpolation within the sphere manifold, the most favourable case for a sphere-trained model; random partitions of this kind are known to overestimate the operational performance of scattering-based regressors compared with spectral holdout protocols~\cite{Genc2026GUJSA}. The size estimate $\hat d$ is evaluated by the relative error $|\hat d - d_v|/d_v$. The following experiments are performed.

\emph{Diagnosis.} Sphere-trained models are applied to the spheroid library, and the error is analyzed as a function of aspect ratio and size. To separate systematic from random error, the ratio $\hat d/d_v$ is compared with the ratio $d_s/d_v$ of the surface-equivalent to the volume-equivalent diameter. For a convex particle in random orientation, the mean projected area equals one quarter of the surface area (Cauchy's theorem), so that $d_s$ is also the orientation-averaged projected-area-equivalent diameter.

\emph{Detection.} Four label-free scores are evaluated for their ability to separate spheroids from held-out spheres, using all spheroids of the library (D1, D2, and D0) as positives and the held-out spheres in the size range of D1 as negatives: the mean distance to the ten nearest training samples in the standardized feature space (kNN distance); the Mahalanobis distance~\cite{Lee2018Mahalanobis} with a shrinkage covariance estimate; the spread of the individual tree predictions of the ET ensemble; and the polarimetric indicator $\langle|Z_{22}/Z_{11} - 1|\rangle$ averaged over angles and wavelengths, computed from independently noisy $Z_{11}$ and $Z_{22}$. Performance is reported as the area under the receiver operating characteristic (AUROC) for each $|k|$. Selective prediction, in which the estimates with the highest scores are rejected, is evaluated on the pooled ID and D1 spheroid test sets. In addition, split-conformal prediction intervals~\cite{Angelopoulos2023} for $\log d_v$ with nominal coverage $1-\alpha = 90\%$ are calibrated on half of the held-out spheres, and their empirical coverage is measured for the remaining spheres and for each aspect ratio of D1, including the Lorenz--Mie spheres of the D1 grid ($\varepsilon = 1$) with an independent noise realization.

\emph{Mitigation.} Four strategies are compared with the sphere-trained profile model, using ET as a common regressor: (a) physical descriptors instead of profile features; (b) a shape-robust feature subset, obtained by ranking all features by the ratio of their within-particle variance across shapes to their total variance, computed on noise-free D1 particles with $k \in \{0, \pm2, \pm4\}$, and retaining the 30\% most robust features; (c) mixed-shape training, in which the D1 spheroids with $k \in \{\pm2, \pm4\}$ are added to the sphere training set; and (d) polydispersity augmentation, in which the sphere spectra are averaged over a Gaussian size distribution with 3\% relative width. All strategies are evaluated on D1 spheroids with aspect ratios that were not used in (b) and (c), on the larger particles of D2, and on the strongly non-spherical particles of D0.

\section{Results}
\label{sec:results}

\subsection{Scattering signatures of non-spherical particles}

Fig.~\ref{fig:shapes}b compares the phase function of an equal-volume sphere, prolate spheroid, and oblate spheroid. Random orientation smooths the interference ripple that dominates the sphere pattern, while the mean angular decay remains similar. Because the sphere-trained models rely on the position and contrast of this ripple, the shape effect is expected to act on the size estimate in a systematic manner. The ratio $Z_{22}/Z_{11}$ departs from unity with increasing scattering angle for both spheroids (Fig.~\ref{fig:shapes}c), providing a signal that is absent for spheres by symmetry.

\subsection{Shape-induced bias of sphere-trained models}

\begin{figure*}[t]
  \centering
  \includegraphics[width=\textwidth]{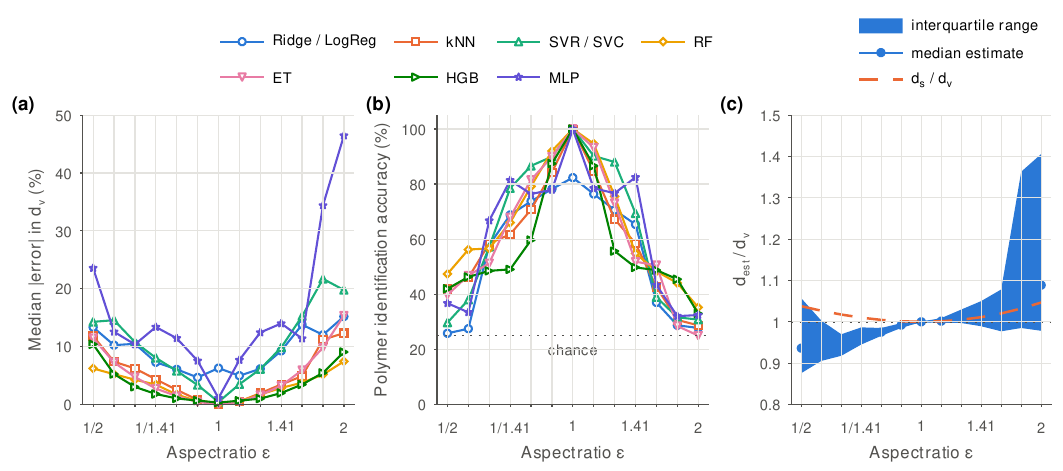}
  \caption{Sphere-trained models applied to D1 spheroids. (a) Median relative error of $d_v$ for seven regressors versus aspect ratio. (b) Polymer identification accuracy of seven classifiers; chance level is 25\%. (c) Ratio of the estimated diameter to $d_v$ for the best regressor (median and interquartile range) compared with the ratio $d_s/d_v$ of the surface-equivalent to the volume-equivalent diameter.}
  \label{fig:diagnose}
\end{figure*}

On held-out spheres, the median size error ranges from \IdMedErrMin\% to \IdMedErrMax\% across the seven regressors, with \BestReg\ performing best (\IdMedErr\%). Applied to spheroids, all regressors show an error that grows with the departure from sphericity (Fig.~\ref{fig:diagnose}a). For the best model, the median error reaches \PrMedErr\% for prolate and \ObMedErr\% for oblate spheroids at the largest aspect ratio of D1, and the largest median error among all models and shapes is \WorstMedErr\%. Polymer identification is affected even more strongly (Fig.~\ref{fig:diagnose}b): the \BestCls\ classifier identifies \ClsIdAcc\% of the held-out spheres correctly, but its accuracy falls to \ClsMinAcc\% for the most affected aspect ratio. This sensitivity follows from the close spacing of the relative indices of PS, PET, and PC (Fig.~\ref{fig:optical}c), which a shape-induced distortion of the angular pattern can readily bridge.

The size bias is systematic. The median ratio $\hat d/d_v$ of the best regressor is \BiasPr\ for the most prolate and \BiasOb\ for the most oblate shape of D1 (Fig.~\ref{fig:diagnose}c), whereas the surface-equivalent diameters are \DsPr\ and \DsOb\ times $d_v$. The sphere-trained estimate therefore does not simply return a different equivalent-sphere diameter; prolate and oblate particles of equal volume are biased differently, which shows that the orientation-averaged ripple structure, rather than the projected area alone, controls the error.

\begin{figure}[t]
  \centering
  \includegraphics[width=0.75\columnwidth]{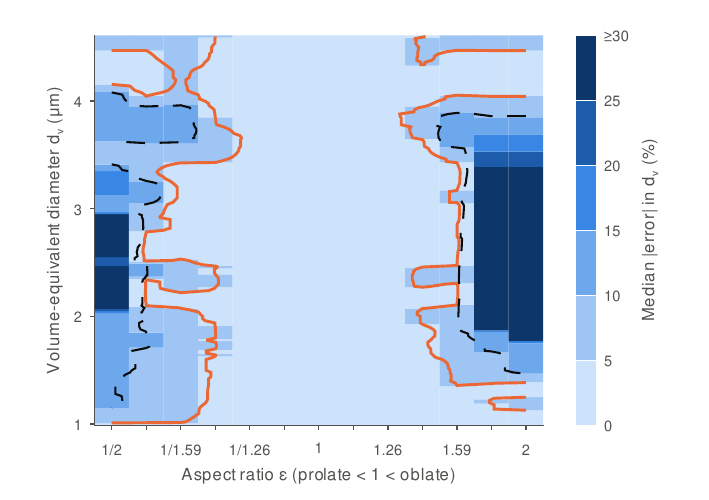}
  \caption{Validity map of the best sphere-trained regressor (\BestReg) over $d_v$ and aspect ratio in domain D1 (median over polymers, followed by a running median over 0.2~$\mu$m in $d_v$ that removes the size-to-size scatter of the interference structure). Contours mark 5\% (solid) and 10\% (dashed) median error.}
  \label{fig:validity}
\end{figure}

Fig.~\ref{fig:validity} resolves the error of the best regressor over size and aspect ratio. The resulting validity map shows that a sphere-trained estimator stays within 5\% error over a band of near-spherical shapes whose width depends on particle size, and identifies the combinations of size and shape for which the sphere assumption must not be used. Such a map provides a practical criterion for deciding whether a sphere-based retrieval is adequate for a given particle population.

\subsection{Detecting shape-induced out-of-distribution inputs}

\begin{figure*}[t]
  \centering
  \includegraphics[width=\textwidth]{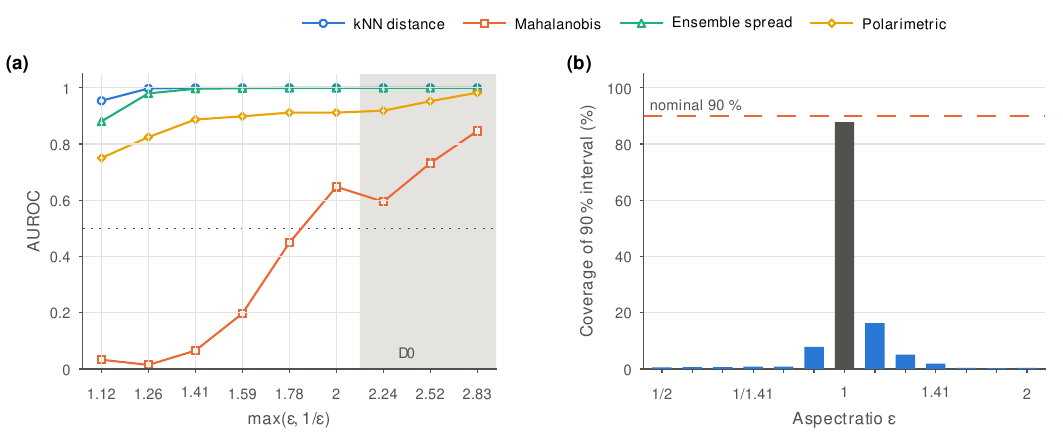}
  \caption{(a) AUROC of four label-free scores for separating the spheroids of the library from held-out spheres, versus $\max(\varepsilon, 1/\varepsilon)$; aspect ratios beyond those of D1 occur only in D0 (shaded). The dotted line marks AUROC = 0.5. (b) Empirical coverage of split-conformal 90\% intervals calibrated on spheres, for each aspect ratio of D1; the grey bar ($\varepsilon = 1$) refers to the Lorenz--Mie spheres of the D1 grid.}
  \label{fig:detect}
\end{figure*}

Shape-induced errors can be recognized without shape labels (Fig.~\ref{fig:detect}a). Averaged over aspect ratios, the \BestDet\ score achieves the highest AUROC (\BestDetMeanAuc), and the separation increases with the departure from sphericity, reaching \AucKnnMax\ for the kNN distance and \AucSpreadMax\ for the ensemble spread at the largest aspect ratio ($\max(\varepsilon, 1/\varepsilon) = \AucEpsMax$, domain D0). The Mahalanobis distance, in contrast, has an AUROC below 0.5 for all aspect ratios up to $\max(\varepsilon, 1/\varepsilon) = \MahaBelowEps$: for these shapes, the spheroids tend to lie closer to the mean of the training distribution, measured with its covariance, than the held-out spheres do, so that a single global distance does not flag them. The polarimetric indicator, which requires a measurement of $Z_{22}$ but no trained model, achieves a mean AUROC of \PolMeanAuc. Because it vanishes identically for spheres, it is complementary to the data-driven scores, whose reference is the training distribution.

Conformal intervals calibrated on spheres are reliable for spheres, with an empirical coverage of \CovId\% at the nominal 90\% level (\CovSphLib\% for the spheres of the D1 grid) and a median relative half-width of \ConfHalf\%. Under shape shift, however, the coverage collapses to as low as \CovMin\% (Fig.~\ref{fig:detect}b), because the exchangeability assumption on which the guarantee rests no longer holds. Narrow intervals from a sphere-calibrated model therefore do not certify an estimate for a non-spherical particle, which makes an explicit detection step essential.

\begin{figure}[t]
  \centering
  \includegraphics[width=0.6\columnwidth]{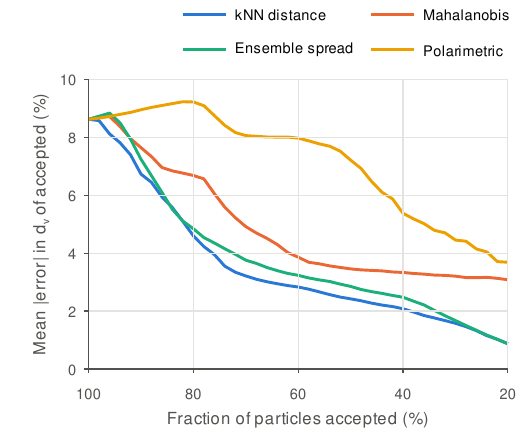}
  \caption{Selective prediction on the pooled set of held-out spheres and D1 spheroids: mean relative error of $d_v$ for the accepted particles versus the accepted fraction, for the four scores.}
  \label{fig:selective}
\end{figure}

Combining a detector with the estimator turns detection into improved accuracy (Fig.~\ref{fig:selective}). With the \BestDet\ score, the mean size error of the pooled test set decreases from \SelAll\% when all particles are accepted to \SelEighty\% when the 20\% most atypical particles are rejected.

\subsection{Mitigation}

\begin{figure*}[t]
  \centering
  \includegraphics[width=\textwidth]{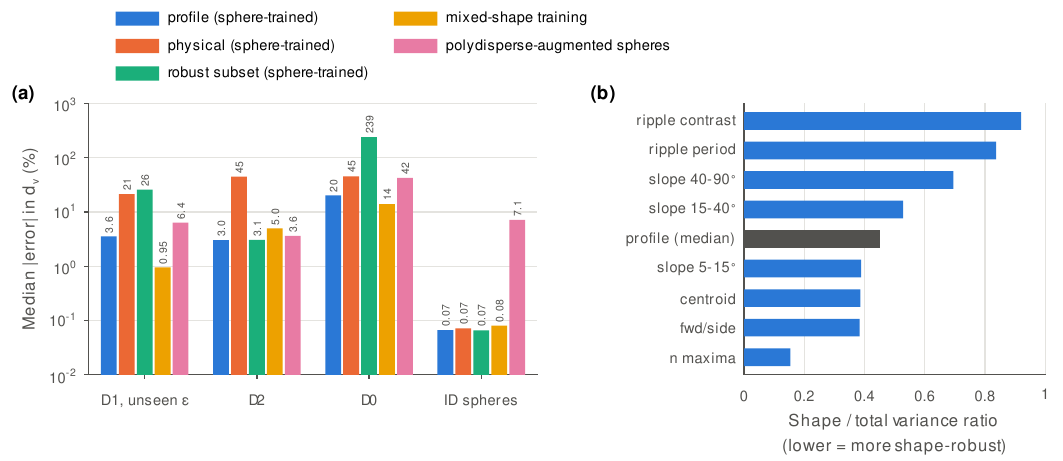}
  \caption{(a) Median relative error of $d_v$ for the mitigation strategies on D1 spheroids with aspect ratios not used for training or feature selection, on D2, on D0, and on held-out spheres (logarithmic axis; values on the bars). (b) Shape sensitivity of the physical descriptors and of the profile features (median), expressed as the ratio of within-particle variance across shapes to total variance.}
  \label{fig:mitigate}
\end{figure*}

Fig.~\ref{fig:mitigate}a compares the mitigation strategies. For D1 aspect ratios that were not used for training or feature selection, the sphere-trained profile model has a median error of \MitBase\%. All three strategies that keep a sphere-only training set increase this error: physical descriptors to \MitPhys\%, the shape-robust feature subset to \MitRobust\%, and polydispersity augmentation to \MitPoly\%. They also increase the error on D0 (for example to \MitPhysDzero\% with physical descriptors and \MitRobustDzero\% with the shape-robust subset), and polydispersity augmentation degrades the accuracy on held-out spheres themselves, to \MitPolyIdErr\%, which is consistent with the smoothing of the interference ripple by size averaging. Mixed-shape training is the most effective strategy: including only four aspect ratios in the training set reduces the error for unseen aspect ratios to \MitMixed\%, while the error on held-out spheres stays at \MitMixedIdErr\% compared with \MitBaseIdErr\% for the sphere-trained model. The benefit carries over to the strongly non-spherical particles of D0 (\MitMixedDzero\% versus \MitBaseDzero\%), but not to the larger particles of D2, for which the error increases from \MitBaseDtwo\% to \MitMixedDtwo\%. The added spheroids are taken from D1 and therefore cover only $d_v \le 4.6~\mu$m; a likely reason for the D2 result is that the mixed-shape model does not extrapolate the shape information to sizes outside this range, so non-spherical training data should span the size range of the target particles. The feature-robustness analysis (Fig.~\ref{fig:mitigate}b) identifies which descriptors are least sensitive to shape; of the \RobustNfeat\ features retained in the robust subset, \RobustFracPhys\% are physical descriptors.

\section{Discussion}
\label{sec:discussion}

The results establish three points that are relevant for scattering-based microplastic analysis. First, a sphere-trained model that is highly accurate on spheres can be substantially and systematically biased for moderately non-spherical particles, and the bias differs between prolate and oblate shapes of equal volume. Reporting accuracy on sphere test sets alone therefore overstates the reliability of such models for environmental particles, and polymer identification among optically similar polymers is particularly exposed. Second, the bias need not go unnoticed: the kNN distance and the ensemble spread, as well as the polarimetric ratio, flag non-spherical inputs without shape labels, whereas a global Mahalanobis distance is not suitable for mildly non-spherical particles, and selective prediction converts this information into lower error on the accepted particles. The failure of sphere-calibrated conformal intervals under shape shift shows why such a check is needed in addition to uncertainty quantification. Third, a small amount of non-spherical training data is enough to generalize to unseen aspect ratios within the size range that the training shapes cover, which suggests that rigorously computed spheroid libraries such as the one presented here can be used directly to train more robust estimators.

The results also suggest a practical workflow for multi-wavelength angular scattering instruments: train on a mixture of spheres and spheroids, monitor incoming measurements with a local distance score such as the kNN distance and, where the optics allow, with $Z_{22}/Z_{11}$, and interpret estimates outside the validity region of Fig.~\ref{fig:validity} with caution. Because the library stores $Z_{12}$ and $Z_{22}$ alongside $Z_{11}$, further polarimetric configurations can be evaluated from the released data without new computations.

The scope of the study defines natural directions for further work. Spheroids are a well-established model for moderately non-spherical particles~\cite{Mishchenko1997JGR,Dubovik2006}, and their use here ensures that every spectrum is numerically exact within the mapped convergence region. Fibers, films, and irregular fragments with larger aspect ratios lie outside this region of the EBCM and can be included with finite-cylinder T-matrix computations~\cite{Mishchenko1996Cylinders} or the discrete dipole approximation~\cite{Yurkin2011ADDA}, which the released pipeline is designed to accommodate. The library assumes homogeneous particles of four polymers in random orientation; weathering, biofilms, and additional polymers such as polyethylene and polypropylene, for which verified visible dispersion data were not available to us, are further extensions. Finally, the simulated noise model represents an intensity-uncalibrated angular measurement; an experimental validation with particles of known shape will be reported separately.

\section{Conclusions}
\label{sec:conclusions}

We quantified the bias that the sphere assumption introduces into machine-learning-based characterization of microplastics from multi-wavelength angular light scattering, using a T-matrix library of randomly oriented spheroids with measured dispersion that was computed within a mapped and cross-validated convergence region. Sphere-trained regressors and classifiers that perform excellently on spheres show systematic, shape-dependent errors, which are summarized in a validity map over size and aspect ratio. Label-free scores such as the kNN distance and the polarimetric ratio $Z_{22}/Z_{11}$ detect the affected inputs, whereas sphere-calibrated conformal intervals do not protect against them. Training on a few spheroidal shapes generalizes to unseen aspect ratios within the size range of the training shapes and preserves accuracy on spheres. The library and code provide a basis for developing and benchmarking shape-aware optical methods for microplastic monitoring.

\section*{Data and code availability}
The simulation package (modified T-matrix sources, configuration files, library generation and merging scripts), the merged scattering library, the analysis code and its output, the MATLAB/GNU Octave scripts for all figures, and the validation data are openly available in Zenodo~\cite{Genc2026Zenodo} at \url{https://doi.org/10.5281/zenodo.24417948}. The full scattering library can also be regenerated with a single command.

\section*{CRediT authorship contribution statement}
\textbf{Sinan Genc:} Conceptualization, Methodology, Software, Validation, Formal analysis, Investigation, Data curation, Writing -- original draft, Writing -- review \& editing, Visualization.

\section*{Declaration of competing interest}
The author declares that he has no known competing financial interests or personal relationships that could have appeared to influence the work reported in this paper.

\section*{Acknowledgements}
The author thanks Prof.\ Alpan Bek (Department of Physics, Middle East Technical University) for providing access to the workstation on which the scattering library was computed, M.~I. Mishchenko and L.~D. Travis for making their T-matrix codes publicly available, and the ARTS development team for maintaining the copy used in this work.

\section*{Funding}
This research did not receive any specific grant from funding agencies in the public, commercial, or not-for-profit sectors.

\section*{Declaration of generative AI and AI-assisted technologies in the writing process}
During the preparation of this work the author used Claude (Anthropic) to assist with language editing. After using this tool, the author reviewed and edited the content as needed and takes full responsibility for the content of the publication.

\bibliographystyle{elsarticle-num}
\bibliography{refs}

\end{document}

%% file: validation_macros.tex
\newcommand{\SphLtwo}{2.8\times10^{-5}}
\newcommand{\SphMax}{9.3\times10^{-4}}
\newcommand{\SphN}{14}
\newcommand{\DdeltLtwo}{9.4\times10^{-6}}
\newcommand{\DdeltN}{48}
\newcommand{\FigOneD}{3.00}
\newcommand{\MrelMin}{1.119}
\newcommand{\MrelMax}{1.214}
\newcommand{\XmaxDone}{47.92}
\newcommand{\XmaxDtwo}{63.97}
\newcommand{\XmaxDzero}{16.04}
\newcommand{\ProdVerN}{886}
\newcommand{\ProdVerMax}{1.5\times10^{-6}}
\newcommand{\ProdVerMed}{3.1\times10^{-8}}

\newcommand{\ProdVerPct}{2}

%% file: macros.tex
\newcommand{\BestReg}{kNN}
\newcommand{\BestCls}{SVC}
\newcommand{\NoisePct}{2}
\newcommand{\IdMedErr}{0.06}
\newcommand{\IdMedErrMin}{0.06}
\newcommand{\IdMedErrMax}{6.48}
\newcommand{\ObMedErr}{12.3}

\newcommand{\PrMedErr}{11.8}

\newcommand{\BiasOb}{1.089}
\newcommand{\DsOb}{1.047}

\newcommand{\BiasPr}{0.936}
\newcommand{\DsPr}{1.038}

\newcommand{\WorstMedErr}{46.5}
\newcommand{\ClsIdAcc}{100.0}
\newcommand{\ClsMinAcc}{29.7}
\newcommand{\AucKnnMax}{1.000}

\newcommand{\AucSpreadMax}{1.000}

\newcommand{\AucEpsMax}{2.83}
\newcommand{\MahaBelowEps}{1.78}
\newcommand{\BestDet}{kNN distance}
\newcommand{\BestDetMeanAuc}{0.995}
\newcommand{\PolMeanAuc}{0.893}
\newcommand{\SelAll}{8.6}
\newcommand{\SelEighty}{4.6}
\newcommand{\ConfHalf}{0.1}
\newcommand{\CovId}{90.1}
\newcommand{\CovMin}{0.3}
\newcommand{\CovSphLib}{87.8}
\newcommand{\MitBase}{3.6}
\newcommand{\MitRobust}{25.8}
\newcommand{\MitMixed}{0.9}
\newcommand{\MitPoly}{6.4}
\newcommand{\MitPhys}{21.2}

\newcommand{\MitBaseIdErr}{0.07}
\newcommand{\MitMixedIdErr}{0.08}
\newcommand{\MitPolyIdErr}{7.1}
\newcommand{\MitBaseDtwo}{3.0}
\newcommand{\MitMixedDtwo}{5.0}
\newcommand{\MitBaseDzero}{20.2}
\newcommand{\MitMixedDzero}{13.9}
\newcommand{\MitRobustDzero}{239}
\newcommand{\MitPhysDzero}{45}
\newcommand{\RobustNfeat}{41}
\newcommand{\RobustFracPhys}{37}